\documentclass[letterpaper,twocolumn,10pt]{article}
\PassOptionsToPackage{hyphens}{url}
\usepackage{silence}
\usepackage{usenix2019_v3}
\usepackage{amsmath}
\usepackage{amssymb}
\usepackage{amsthm}
\usepackage{booktabs}
\usepackage{graphicx}
\usepackage{subcaption}
\usepackage{algorithm}
\usepackage[noend]{algpseudocode}

\algblockdefx[On]{On}{EndOn}[1]{\textbf{on} #1 \textbf{do}}{}
\algtext*{EndOn}
\algnewcommand{\IfThen}[2]{\State \algorithmicif\ #1\ \algorithmicthen\ #2}
\algnewcommand{\ElsIfThen}[2]{\State \algorithmicelse\ \algorithmicif\ #1\ \algorithmicthen\ #2}
\algnewcommand{\ElseThen}[1]{\State \algorithmicelse\ #1}
\algrenewcommand\algorithmicindent{1em}

\newtheorem{theorem}{Theorem}

\makeatletter
\renewcommand\section{\@startsection{section}{1}{\z@}{-2.0ex plus -0.5ex minus -0.2ex}{1.2ex plus 0.2ex}{\reset@font\large\bf}}
\renewcommand\subsection{\@startsection{subsection}{2}{\z@}{-1.8ex plus -0.5ex minus -0.2ex}{0.8ex plus 0.2ex}{\normalfont\large\bfseries}}
\renewcommand\subsubsection{\@startsection{subsubsection}{3}{\z@}{-1.5ex plus -0.5ex minus -0.2ex}{0.6ex plus 0.2ex}{\normalfont\normalsize\bfseries}}
\renewcommand\paragraph{\@startsection{paragraph}{4}{\z@}{1.2ex plus 0.5ex minus 0.2ex}{-\fontdimen2\font plus -\fontdimen3\font minus -\fontdimen4\font}{\normalfont\normalsize\bfseries}}
\makeatother

\makeatletter
\def\@maketitle{\newpage
 \begin{center}%
  {\Large\bf \@title \par}%
  \ifx\@author\@empty\else
   \vskip 0.375in minus 0.300in
   {\large\it
    \lineskip .5em
    \begin{tabular}[t]{c}\@author
    \end{tabular}\par}%
  \fi
 \end{center}%
 \vskip 1em
}
\makeatother

\usepackage{xspace}
\usepackage{enumitem}
\usepackage{pifont}

\newcommand{\sys}{Nimbus\xspace}
\newcommand{\qwen}{Qwen3.6-35B-A3B\xspace}
\newcommand{\gptoss}{GPT-OSS-20B\xspace}

\newcommand{\ignore}[1]{}

\setlist[itemize,1]{label=\textbullet,leftmargin=1.2em,labelsep=0.4em,topsep=2pt,itemsep=2pt,parsep=0pt,partopsep=0pt}
\setlist[enumerate,1]{label=\arabic*.,leftmargin=1.5em,labelsep=0.4em,topsep=2pt,itemsep=2pt,parsep=0pt,partopsep=0pt}

\begin{document}

\date{}

\title{\fontsize{13.6}{16}\selectfont \bf Hybrid Inference: Serving LLMs on Local GPUs with SLO-Aware Remote Offloading}

\author{
  {\rm Glen Liu$^{1}$\quad Muxin Tian$^{2}$\quad Yiyu Liu$^{1}$\quad Zhaoyuan Su$^{3}$\quad Juncheng Yang$^{1}$} \\[0.5em]
  $^{1}$Harvard University\qquad $^{2}$University of Toronto\qquad $^{3}$Snowflake AI Research
}

\maketitle

\begin{abstract}
Demand for large language model (LLM) inference has grown rapidly due to agents, while open-weight models and local hardware have become increasingly capable.
Serving LLMs on local hardware is more economical than relying solely on remote providers, but fixed resources become a bottleneck during traffic spikes, leading to long queueing delays and high tail latencies.
We formulate this problem as the hybrid inference problem: when and what to offload to minimize cost while not violating latency service-level objectives (SLOs).
We show that this problem is NP-hard, and introduce two strawman policies, Eager and Lazy, to address it.

We present \sys{}, an SLO-aware router that uses a calibrated timing model to keep local hardware saturated by offloading requests only when they cannot be served locally in time.
We evaluate \sys{} on a diverse set of configurations and production traces as well as on live production traffic.
\sys{} reduces SLO violations from 50.3\% of requests to 0.23\% compared to serving all requests locally, and reduces remote cost by 87.3\% compared to always offloading.
Against Eager, the best strawman policy, \sys{} reduces remote cost by 55.3\% and has 5.4$\times$ fewer SLO violations.
We implemented \sys{} in a production system, reducing SLO violations by 7.5$\times$. Users of the production system now finish end-to-end coding tasks 2.1$\times$ faster while offloading only about 2\% of requests.
\end{abstract}

\section{Introduction}
\suppressfloats[t]
\begin{figure}[t]
  \centering
  \includegraphics{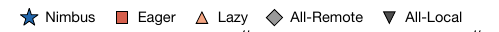}\\
  \makebox[\columnwidth][c]{%
    \subcaptionbox{Datacenter deployment\label{fig:headline-datacenter}}{\includegraphics{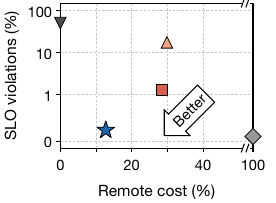}}%
    \subcaptionbox{Personal deployment\label{fig:headline-personal}}{\includegraphics{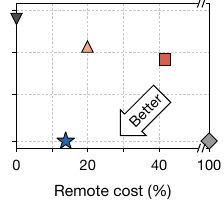}}%
  }
  \caption{Remote cost, as a percentage of All-Remote's, against SLO violations for each policy on a replay of the FreeInference agentic coding trace~\cite{nixon2026requests}, in the datacenter deployment (a), which runs Qwen3.6-35B-A3B on SGLang~\cite{zheng2024sglang} on an H100, and the personal deployment (b), which runs GPT-OSS-20B on llama.cpp~\cite{gerganov2023llamacpp} on a DGX Spark (\S\ref{sec:deployments}). 
  }
  \label{fig:headline}
\end{figure}

Agentic coding has rapidly increased demand for LLM inference, and many inference providers now cite software development as the primary use of their models~\cite{aubakirova2026stateofai,anthropic2026economicindex}.
Open-weight models have also improved quickly: the most capable ones now trail the best closed models by an average of four months~\cite{edwards2026openclosed}.
As users need more tokens~\cite{pichai2025io}, and as medium-sized models~\cite{xiao2025densing} and consumer GPUs~\cite{somala2025consumergpu} become more capable, owning local hardware becomes more appealing~\cite{raad2026opencode}.

Serving LLM traffic entirely on local hardware is challenging for most users and enterprises because demand is bursty and unpredictable~\cite{wang2025burstgpt,nixon2026requests}.
When requests arrive faster than the local system can serve them, queues build up~\cite{kleinrock1975queueing}, increasing tail latency~\cite{dean2013tail} and causing service-level objective (SLO) violations~\cite{patke2024qlm}.
Provisioning enough hardware to handle these infrequent peaks would leave much of it idle between bursts~\cite{zhang2019mark}.

We propose hybrid inference, which brings cloud bursting~\cite{guo2012seagull} to LLM serving: offloading requests to a remote provider during bursts to meet SLOs.
To the best of our knowledge, supplementing local hardware with remote providers for inference is unexplored.
We formalize this as the \emph{hybrid inference problem}: when and what to offload to minimize cost while not violating latency SLOs.
We show that it is NP-hard and contribute two strawman policies to address it.
Eager offloads a request whenever the local engine cannot start it immediately, as spillover does today~\cite{azure2025spillover}; Lazy waits until the latest moment at which the remote provider can still meet the request's SLO.

We present \sys{}, an SLO-aware router that serves as many requests locally as possible by offloading only the requests it predicts cannot be served locally in time.
At its core is a new policy, Certified Commitment, that combines a calibrated timing model of the local engine with live updates to forecast how long each request will take to serve locally and remotely. 

We evaluate \sys{} on a diverse set of models (\qwen~\cite{qwen2026qwen36}, \gptoss~\cite{openai2025gptoss}, and GLM-5.3-Flash~\cite{zai2026glm53flash}), hardware (NVIDIA H100, H200, and DGX Spark~\cite{nvidia2026dgxspark}), and serving engines (SGLang~\cite{zheng2024sglang} and llama.cpp~\cite{gerganov2023llamacpp}), replaying production coding and chat traces~\cite{nixon2026requests,wang2025kvcache}.
On the coding trace in the datacenter deployment, \sys{} reduces SLO violations from 50.3\% of requests to 0.23\% compared to serving all requests locally, and reduces remote cost by 87.3\% compared to always offloading.
Against Eager, the best strawman policy, \sys{} reduces remote cost by 55.3\% and has 5.4$\times$ fewer SLO violations (from 1.27\% of requests to 0.23\%; Figure~\ref{fig:headline-datacenter}).

We integrated \sys{} into a live production system. Over 24 hours of live traffic, \sys{} had 7.5$\times$ fewer local SLO violations than the previous day, when all requests were served locally, while offloading 2.03\% of requests.
To examine end-to-end user experience, we replayed SWE-bench Verified~\cite{jimenez2024swebench,openai2024swebenchverified} through the same production system:
\sys{} completed coding tasks 2.1$\times$ faster than serving all requests locally.

In summary, we make the following contributions:
\begin{itemize}
  \item We formulate the hybrid inference problem of deciding when and what to offload to minimize cost while not violating latency SLOs, show that it is NP-hard, and propose two strawman policies as baselines.
  \item We design Certified Commitment, a policy that offloads a request only when a calibrated timing model finds that it cannot be served locally without violating its SLOs.
  \item We implement Certified Commitment in \sys{}, an SLO-aware router built as a library and an optional server, and show that \sys{} reduces cost and SLO violations compared to today's serving approaches and our strawman policies.
\end{itemize}

\section{Background and Motivation}

\subsection{LLM Inference}
LLM inference executes in two distinct phases: \emph{prefill} and \emph{decode}~\cite{zhong2024distserve}.
During prefill, the engine processes the tokenized input prompt in parallel to populate the attention key-value vectors, known as the \emph{KV cache}~\cite{kwon2023vllm,zheng2024sglang}, and emits the first output token.
During decode, it generates subsequent output tokens autoregressively one step at a time, attending over and appending to the KV cache until completion.

Serving engines differ in how they schedule prefill alongside decode.
With \emph{exclusive batching}~\cite{zhang2026ebplus}, as in the default SGLang configuration we use, a prefill step runs separately from decode.
While that step runs, requests already decoding wait for their next token.
With \emph{mixed batching}~\cite{agrawal2024sarathi}, as in vLLM~\cite{kwon2023vllm} and llama.cpp~\cite{gerganov2023llamacpp}, a step can combine decode tokens with chunks of a prefill.

\paragraph{Prefix caching.}
Modern serving engines keep KV cache entries across requests as a \emph{prefix cache}~\cite{zheng2024sglang}, so a request that shares its leading tokens with an earlier one reuses their KV state instead of recomputing it during prefill.
This cross-request sharing is critical to multi-turn and agentic coding workloads, where a single user task triggers many follow-up tool-call requests~\cite{liu2026copilot,zhu2026tracelab} grouped into \emph{sessions} that incrementally append tokens to a shared prefix.
The amount of prefill work depends on how much of the prompt is already cached, not just on its total length.
A long prompt with a cached prefix can require little new computation (a \emph{warm prefill}), whereas one with little or no cached prefix can require substantially more (a \emph{cold prefill}).

\subsection{Serverless Inference}
Besides serving LLMs on their own hardware, users can rely on a remote provider.
A remote provider has two primary offerings: rented hardware and \emph{serverless inference}.
With rented hardware, a customer pays a fixed hourly price for GPUs and runs their own serving stack on them.
With serverless inference, the remote provider instead serves requests sent to its network endpoint on its own hardware.
Serverless inference is popular with customers who lack the budget to buy hardware or the scale to rent GPUs, so competitive remote providers serve the most popular open-weight models, such as DeepSeek V4 and Kimi K3, this way.

\subsection{Local Versus Remote Serving}
\label{sec:local-serving}
\paragraph{Capable open-weight models and local hardware.}
The most capable open-weight models now trail the best closed models by an average of four months~\cite{edwards2026openclosed}.
Smaller models improve as quickly: the capability that a model packs into each parameter doubles every few months~\cite{xiao2025densing}, and open models that fit on a single consumer GPU match the frontier of 6 to 12 months earlier~\cite{somala2025consumergpu}.
Local hardware has kept pace: a desktop NVIDIA DGX Spark has up to 128\,GB of unified memory and runs models of up to 200 billion parameters~\cite{nvidia2026dgxspark}, enough for \gptoss, which it serves in our evaluation (\S\ref{sec:deployments}).

\paragraph{Cost of remote providers.}
Under serverless inference, customers pay per input and output token, often with a discount for cached prefix tokens.
Because cost scales linearly with token volume, applications with sustained inference demand, reaching billions of tokens per week~\cite{singh2024roblox} and beyond, accumulate substantial recurring API costs when relying solely on remote providers.

\paragraph{Cost of local hardware.}
In contrast, local hardware incurs a fixed cost determined by its purchase price.
For example, a single NVIDIA H100 costs roughly \$35,000.
Running \qwen~\cite{qwen2026qwen36}, a popular general-purpose open-weight model, an H100 serves a peak of about 24 million input and 12 million output tokens an hour.
Sending this traffic to a remote provider would cost about \$13 per hour, so a highly utilized H100 breaks even after about four months.

Thus, once traffic is high enough to keep local GPUs well utilized, purchasing hardware becomes more economical than paying per token remotely.
Unlike remote cost, however, this hardware cost is fixed: an operator pays it whether or not the hardware serves a request, so operators want to keep their local GPUs busy.
For example, OpenCode, a coding agent that offers subscription access to open-weight models, announced in November 2026 that it serves models such as DeepSeek V4.1 Flash and GLM 5.3 entirely from its own GPUs, at prices 60\% below those of serverless providers~\cite{raad2026opencode}.

\begin{figure}[t]
  \centering
  \subcaptionbox{Batching tradeoff\label{fig:throughput-latency}}{%
    \includegraphics[width=0.48\columnwidth]{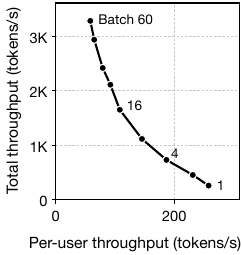}}%
  \hfill
  \subcaptionbox{One-week traces\label{fig:trace-days}}{%
    \includegraphics[width=0.48\columnwidth]{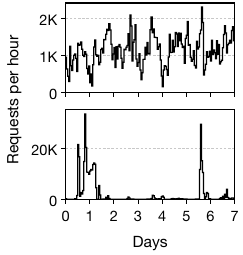}}%
  \caption{(a)~Total throughput for all users against each individual user's throughput, in output tokens per second, as the batch grows from 1 to 60 requests. (b)~Requests per hour over one week of a coding trace~\cite{nixon2026requests} (top) and a chat trace~\cite{wang2025burstgpt} (bottom).}
  \label{fig:motivation}
\end{figure}

\paragraph{Control and visibility.}
Owning the hardware also lets operators control how requests are served.
Larger batches raise total throughput but slow each user~\cite{agrawal2024sarathi,chen2025inferencemax} (Figure~\ref{fig:throughput-latency}), and remote providers tend to favor large batches.
Local operators can instead tune batching to their latency targets and add optimizations such as speculative decoding~\cite{leviathan2023speculative,chen2023speculative}.
Local engines also report which prefixes are cached and when they are evicted~\cite{vllm2026kvevents}, whereas remote providers cache prefixes only on a best-effort basis~\cite{deepseek2026caching,openai2026caching}.
\sys{} relies on this visibility to decide whether the local engine can serve a request in time (\S\ref{sec:protocol}).

\subsection{Offloading to a Remote Provider}
\paragraph{Local-only capacity limits.}
When traffic approaches the local engine's serving capacity, requests wait longer and tail latency can rise sharply~\cite{kleinrock1975queueing}.
LLM traffic is bursty~\cite{wang2025burstgpt}, as Figure~\ref{fig:trace-days} shows for coding and chat workloads.
Even at a steady request rate, a few long prompts that miss the prefix cache can cause a spike in prefill work.
Hardware sized for peak load sits mostly idle during normal periods.
On the other hand, sizing for average load causes queueing, prefix-cache thrashing~\cite{huang2026bursts,lu2026trap}, and SLO violations when bursts arrive.

\paragraph{Tradeoffs in offloading.}
When the local engine is busy, an inference gateway can offload requests to a remote provider.
Offloading immediately can incur unnecessary charges for requests that the local engine could serve on time after a short wait, especially those with cached prefixes.
Delaying offload, however, can leave too little time for the provider to return the first token by the deadline.

Local admission also affects other requests.
A long cold prefill can finish in time to meet the new request's first-token deadline while delaying token generation for requests already decoding.
It can also evict prefixes that later turns would otherwise reuse.
Keeping remote costs low while meeting latency targets therefore requires an offloading policy that considers both how long a request can wait before offloading and how running it locally affects other requests.

\section{Problem Formulation}
We formalize local-to-remote request scheduling as the \emph{hybrid inference problem}.
Given fixed local hardware and a remote provider, a policy must decide which requests to offload and when to offload them.
We define optimality under two prioritized objectives:
\begin{enumerate}
  \item Minimize the number of SLO violations.
  \item Among policies that achieve the first objective, minimize remote cost.
\end{enumerate}

\begin{theorem}[NP-hardness]\label{thm:hardness}
  The hybrid inference problem is NP-hard, even without considering future request arrivals.
\end{theorem}

\begin{proof}
  We prove that this problem is NP-hard via a reduction from Subset Sum~\cite{garey1979computers}.
  The Subset Sum problem is as follows: given $n$ numbers $s_1, s_2, \dots, s_n$ and a target $K$, is there a subset of the numbers that sums to $K$?

  To reduce, suppose $n$ requests arrive at the same moment, with request $i$ having $s_i$ total input and output tokens.
  Suppose that the local engine's \emph{KV pool}, the memory that holds its KV cache, has a capacity of $K$ tokens, and that the remote provider charges \$1 per input and output token.
  Suppose further that each request meets its TTFT SLO (\S\ref{sec:slo}) if and only if it is served immediately, either locally or remotely.
  Then, the cost of serving these requests is equal to the total number of tokens minus the number of tokens served locally, and the floor on the optimal cost is therefore $\sum_i s_i - K$.
  An oracle for the hybrid inference problem then returns the optimal cost $V$, and the answer to this instance of Subset Sum is yes if and only if $V = \sum_i s_i - K$.
\end{proof}

\subsection{Target Deployments}
\label{sec:deployments}
We consider two practical deployments in which the hybrid inference problem is of particular concern and show \sys{}'s effectiveness in each.
The first is the \emph{datacenter} deployment, in which an operator owns datacenter-class GPUs of NVIDIA's Hopper generation (e.g., the H100) or newer.
The second is the \emph{personal} deployment, in which an operator owns desktop-class hardware, such as an NVIDIA DGX Spark or RTX PRO 6000.
As open-weight models and desktop hardware improve, this deployment is increasingly practical (\S\ref{sec:local-serving}).
In both, the operator has too little hardware to absorb a burst and too little reason to buy more, and must choose between paying a remote provider and degrading the user experience.
In our evaluations, the datacenter deployment runs \qwen on a single H100, and the personal deployment runs \gptoss on a single DGX Spark.

\subsection{Service-Level Objectives}
\label{sec:slo}
\paragraph{TTFT SLO.}
The \emph{time to first token} (TTFT) of a request is how long it takes for its first token to be produced~\cite{agrawal2024etalon}.
The TTFT SLO bounds the time from a request's arrival to its first token.
We construct our TTFT SLO under two principles:
\begin{enumerate}
  \item The TTFT SLO grows linearly with the number of prompt tokens.
  \item The remote provider can meet it if the request is offloaded at the earliest possible point, on arrival.
\end{enumerate}

We therefore define the TTFT SLO as \[ T(p) = k\, m(p) = T_0 + T_1 p, \] where $p$ is the number of prompt tokens, $m(p)$ is the model's \emph{median provider line}, $k$ is the \emph{scale-up factor}, and $T_0$ and $T_1$ are the resulting intercept and slope.
Conceptually, the median provider line is a line that tracks, for a $p$-token prompt, the median first-token latency across the model's providers.
Given the median provider line and a selected remote provider, the scale-up factor is then the smallest factor at which that provider serves a request on time for every prompt length $p$.

\paragraph{Constructing the TTFT SLO curve.}
To build a faithful TTFT SLO curve, we chose three widely used remote providers for each model via OpenRouter~\cite{openrouter2026}: AkashML, DeepInfra, and Parasail for the Qwen model, and CoreWeave, DeepInfra, and Parasail for the GPT-OSS model.
For each provider, we ran a 30-minute probe with requests of prompt lengths that ranged from 256 to each model's context length, with about 40 requests per prompt length.

With those samples, we drew two different lines.
First, to derive $m(p)$, we took the median time across the three providers at each prompt length and fitted the lowest possible straight line on or above each median.
Second, we derived the \emph{P95 line} for each remote provider to conservatively account for noise in profiling and live serving.
To do so, we computed a latency ratio for each sample, which is the latency for that specific request divided by the median latency for that prompt length.
Then, we took the 95th percentile over all such latency ratios and multiplied it by the median latency at every prompt length.
With those values, we similarly fitted the lowest straight line on or above each data point.

We selected Parasail as the common remote provider to serve remote traffic in both the datacenter and personal deployments.
With the median provider line and Parasail's own P95 line, we calculated the minimum scale-up factor $k$ to derive the TTFT SLO\@.
The resulting TTFT SLO curves (in milliseconds) for the datacenter and personal deployments were
\begin{align*}
  T_{\mathrm{Datacenter}}(p) &= 800.9 + 0.16495p, \\
  T_{\mathrm{Personal}}(p) &= 4166.6 + 0.66p,
\end{align*}
giving us the following TTFT SLOs per prompt length (Table~\ref{tab:ttft-slo}):

\begin{table}[ht]
  \centering
  \caption{The TTFT SLO, in seconds, at various prompt lengths in each deployment, where 1K is 1,000 tokens. The personal deployment's model (\gptoss) takes prompts of up to 131,072 tokens.}
  \label{tab:ttft-slo}
  \setlength{\tabcolsep}{4pt}
  \begin{tabular}{lrrrrrr}
    \toprule
    Prompt length & 1K   & 8K   & 16K   & 32K   & 100K  & 200K  \\
    \midrule
    Datacenter    & 0.97 & 2.12 & 3.44  & 6.08  & 17.30 & 33.79 \\
    Personal      & 4.83 & 9.45 & 14.73 & 25.29 & 70.17 & --    \\
    \bottomrule
  \end{tabular}
\end{table}

\paragraph{TPOT SLO.}
The \emph{time per output token} (TPOT) is defined as the mean time taken to produce each output token for a request, excluding the first one~\cite{zhong2024distserve}.
We set the TPOT SLO to 50\,ms for our datacenter deployment and to 100\,ms for our personal deployment.

\subsection{Baseline and Strawman Policies}
\label{sec:strawman}
\begin{figure}[t]
  \centering
  \includegraphics[width=\columnwidth]{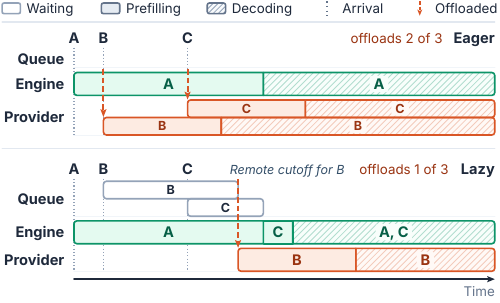}
  \caption{Eager and Lazy on the same three requests. Eager offloads B and C on arrival because the local engine is busy. Lazy queues both requests, offloading B at its remote cutoff and starting C locally when capacity becomes available.}
  \label{fig:strawmen}
\end{figure}

Before presenting our design, we describe four reference policies that represent common baselines and natural offloading heuristics.
\emph{All-Local} and \emph{All-Remote} send every request to the local engine and the remote provider, respectively.
The other two, \emph{Eager} and \emph{Lazy}, use both paths, differing in whether they offload immediately when the local engine is busy or wait for local capacity (Figure~\ref{fig:strawmen}).

\subsubsection{Eager}
\label{sec:spillover}
Eager offloads a request on arrival unless the local engine can start it immediately.
This gives the remote provider as much time as possible to return the first token, but may incur higher charges for requests that could still meet their deadlines locally after a short wait.

\subsubsection{Lazy}
\label{sec:cutoff}
Lazy holds requests that cannot start immediately in a waiting queue.
A queued request can wait until its \emph{remote cutoff}, which is the latest time it can be offloaded and still meet its TTFT SLO according to the remote provider's profiled P95 line (\S\ref{sec:slo}).
If the prefill can start before the cutoff, Lazy serves the request locally; otherwise, it offloads it at the cutoff.

\section{Design}
\label{sec:design}
\begin{figure*}[t]
  \centering
  \subcaptionbox{Request flow\label{fig:arch-flow}}{\includegraphics{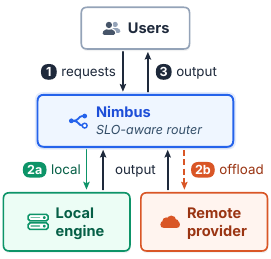}}%
  \hfill\textcolor{black!20}{\rule[4pt]{0.6pt}{116pt}}\hfill%
  \subcaptionbox{\sys{} internals\label{fig:arch-internals}}{\includegraphics{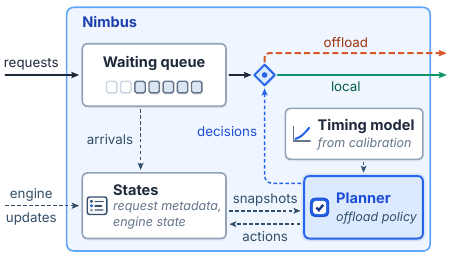}}%
  \hfill\textcolor{black!20}{\rule[4pt]{0.6pt}{116pt}}\hfill%
  \subcaptionbox{Deployment options\label{fig:arch-deployment}}{\includegraphics{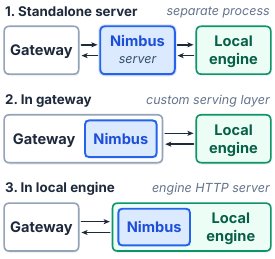}}%
  \caption{The architecture of \sys{}. (a)~End-to-end request and output flow: \sys{} receives requests~(1), routes each either to the local engine~(2a) or offloads it to the remote provider~(2b), and returns output~(3). (b)~Internal components of \sys{}: arriving requests wait in the waiting queue while States tracks request metadata and engine state; the Planner uses the calibrated timing model and state snapshots to issue local or offload decisions. (c)~Deployment options: \sys{} can run as a standalone server or be embedded inside a custom gateway or the local engine's HTTP server.}
  \label{fig:architecture}
\end{figure*}

Figure~\ref{fig:architecture} illustrates the architecture of \sys{}.
\sys{} is an SLO-aware router that decides, for each request, whether the local engine or the remote provider serves it.
It has two implementations: the \emph{\sys{} library} (or \emph{library}), which holds the core decision logic, and an optional \emph{\sys{} server} (or \emph{server}).
The library exposes a minimal interface (the \emph{\sys{} protocol}, or \emph{protocol}) to a \emph{host process}, allowing operators to integrate \sys{} into their serving stack.
The \sys{} server is a ready-made host: it runs the library as a proxy between the gateway and the local engine.

\subsection{Components}
\paragraph{\sys{} library.}
The library consists of two main components:
\begin{enumerate}
  \item \emph{States.} On each host event, States updates its record of waiting requests, active local execution, and local prefix-cache state, then passes a state snapshot to the Planner.
  \item \emph{Planner.} The Planner makes routing decisions from each snapshot using the configured policy and returns them through States to the host.
  For each waiting request, it chooses to serve locally, offload remotely, or continue waiting.
  For instance, under the Lazy policy (\S\ref{sec:cutoff}), it serves a request locally once the engine frees up, and offloads it if the request reaches its remote cutoff first.
\end{enumerate}

\begin{figure}[t]
  \centering
  \includegraphics[width=\columnwidth]{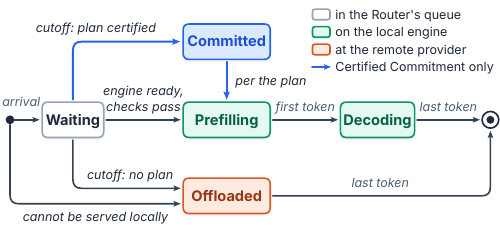}
  \caption{Request lifecycle in \sys{}. Requests wait in \sys{} until dispatched locally or until their remote cutoff, where they are committed if certified and offloaded otherwise. The blue commitment path applies only under Certified Commitment.}
  \label{fig:lifecycle}
\end{figure}

Figure~\ref{fig:lifecycle} illustrates a request's lifecycle.
On arrival, the host tokenizes\footnote{\sys{} does not require an accurate token count and can use an approximate value if needed.} the request and notifies the library, which enqueues it in its waiting queue and evaluates it on each Planner pass until it is dispatched locally or offloaded remotely.

\paragraph{\sys{} server.}
The \sys{} server sits between the gateway and the local engine, implementing the protocol to relay requests, engine updates, and routing decisions.
Operators who prefer to avoid an extra proxy hop can instead embed the library directly into their gateway or local engine (Figure~\ref{fig:arch-deployment}).

\subsection{Protocol}
\label{sec:protocol}
The protocol is the contract between the library and the running host process.
It formalizes what the host tells the library, both on initialization and during its lifetime, and what the library returns to the host.

\paragraph{On startup.}
At startup, the host initializes the library with a calibrated timing profile of the local engine (\S\ref{sec:calibration}), which predicts prefill and decode step latencies.
The library is also configured with the engine's resource limits, including KV pool capacity in tokens and maximum running requests, along with the TTFT and TPOT SLOs and the remote provider's profiled P95 line (\S\ref{sec:slo}).

\paragraph{On events.}
During execution, the host reports request arrivals, output tokens, completions, and prefix-cache changes.
In response, the library instructs the host to send each waiting request to the local engine or to offload it.
To avoid stale engine state, the \sys{} server runs on the same machine as the local engine.

\subsection{Certified Commitment}
\label{sec:cc}
\begin{algorithm}[t]
  \caption{Certified Commitment}
  \label{alg:cc}
  \small
  \begin{algorithmic}[1]
    \Statex \textbf{State:} the committed requests; the plan, a schedule of prefill and decode steps
    \Statex \textbf{Invariant:} the plan keeps every TTFT and TPOT SLO
    \On{\textsc{EngineReady}} \Comment{a step ended, or the engine is idle}
      \State batch $\gets$ plan's next step if it is a prefill, else empty
      \For{each waiting request $w$, in arrival order}
        \If{batch with $w$ is \textproc{Admissible} and \textproc{Certify} produces \newline \hspace*{3.2em} a plan for all committed requests after prefilling it}
          \State add $w$ to batch and adopt new plan
        \EndIf
      \EndFor
      \IfThen{batch is empty}{let the engine decode}
      \ElseThen{send batch to the local engine to prefill}
    \EndOn
    \On{\textsc{RemoteCutoff}($r$)}
      \IfThen{\textproc{Certify} produces a plan for committed requests with $r$ \newline \hspace*{2.2em}}{commit $r$ and adopt new plan}
      \ElseThen{offload $r$}
    \EndOn
    \Function{Certify}{requests}
      \State plan $\gets$ empty
      \While{there are requests not in plan}
        \If{the earliest are \textproc{Admissible} as plan's next step}
          \State add them to plan as a prefill step
        \EndIf
        \ElsIfThen{a decode step breaks a TTFT or TPOT SLO \newline \hspace*{3.2em}}{\Return no plan}
        \ElseThen{add a decode step to plan}
      \EndWhile
      \State \Return plan
    \EndFunction
    \Function{Admissible}{batch} \Comment{using the timing model}
      \State \Return whether batch fits capacity and keeps every SLO
    \EndFunction
  \end{algorithmic}
\end{algorithm}

Certified Commitment (CC) is the policy in the Planner.
It aims to serve as many requests locally as possible without violating SLOs, using the calibrated local timing model and the remote provider's P95 line.
Algorithm~\ref{alg:cc} outlines it.

\begin{figure}[t]
  \centering
  \begin{subfigure}{\columnwidth}
    \centering
    \includegraphics[width=\columnwidth]{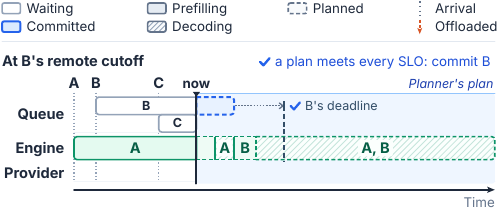}
    \caption{The state at the first remote cutoff. The plan prefills B before its TTFT deadline, so B is committed and stays local.}
    \label{fig:commitment-commit}
  \end{subfigure}
  \par\vspace{4pt}
  \begin{subfigure}{\columnwidth}
    \centering
    \includegraphics[width=\columnwidth]{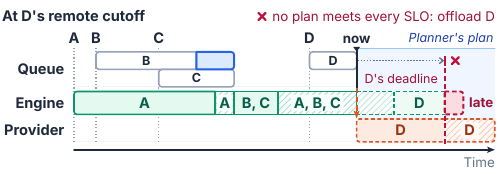}
    \caption{The state at the second remote cutoff. C, which was still waiting when B's batch was sent, has joined it. For D, the engine must keep decoding before it can prefill again to not violate any request's TPOT SLO, and that prefill would end past D's deadline, so D is offloaded.}
    \label{fig:commitment-offload}
  \end{subfigure}
  \caption{An example of Certified Commitment for four requests.}
  \label{fig:commitment}
\end{figure}

Certified Commitment combines \emph{certification} and \emph{commitment}.
At any time, the Planner maintains a \emph{plan}, a future schedule of prefill batches and decode steps for all requests that are running or scheduled to run locally.
A plan is \emph{certified} if every step in it satisfies all SLOs under the timing model.
Each candidate prefill batch must pass \textproc{Admissible}:
\begin{enumerate}
  \item \textbf{Capacity:} it fits in the KV pool and the running-request cap, assuming no decoding request finishes.
  \item \textbf{TPOT SLO:} prefilling it does not break any decoding request's TPOT SLO, assuming the next token could be the last one.
  \item \textbf{TTFT SLO:} every request in the batch finishes prefill within its TTFT SLO.
\end{enumerate}
\emph{Commitment} keeps a waiting request in the local queue past its remote cutoff only when it can join a certified plan, and every later decision must preserve that plan's SLO guarantees.

Algorithm~\ref{alg:cc} makes routing and offloading decisions on two events: \textsc{EngineReady} and \textsc{RemoteCutoff}.
First, on \textsc{EngineReady}, which fires at an engine-step boundary or when the engine is idle, the Planner scans waiting requests in arrival order and adds each to the next prefill batch if \textproc{Certify} preserves a certified plan.
Second, on \textsc{RemoteCutoff}, which fires when a waiting request reaches its remote cutoff, Lazy would offload the request immediately, whereas CC first checks whether \textproc{Certify} can include it locally (Figure~\ref{fig:commitment}).
If a plan exists, CC commits the request to stay local (Figure~\ref{fig:commitment-commit}), and otherwise offloads it (Figure~\ref{fig:commitment-offload}).
The remote cutoff leaves room for the remote provider's P95 latency, including network and queueing delays, so a request past its cutoff can often still be prefilled locally in time.
Commitment helps most when the TTFT SLO is near that P95 line (\S\ref{sec:ablation-commitments}).

\subsection{Calibration}
\label{sec:calibration}
To certify plans, the Planner relies on a timing model of the local engine's prefill and decode step latencies.
\sys{} builds this model with an offline calibration pass that probes the local engine across representative batch sizes and sequence lengths.
The resulting profile is saved to a JSON file and needs to be generated only once per model, engine, and hardware configuration.
In our H100 setup running \qwen with SGLang~\cite{zheng2024sglang}, calibration took about 8 minutes.

\section{Evaluation}
In this section, we evaluate \sys{} to answer the following questions:
\begin{itemize}
    \item Does \sys{} meet SLOs where today's serving approaches fail?
    \item Does \sys{} spend less on the remote provider than the strawman policies while still meeting SLOs?
    \item Does \sys{} use local hardware more efficiently?
    \item Does \sys{} improve user experience in live production and on end-to-end coding tasks?
\end{itemize}

\subsection{Setup}
\label{sec:setup}

\subsubsection{Comparison Policies}
We evaluated \sys{} against two baseline policies, All-Local and All-Remote, and our two strawman policies, Eager and Lazy.
As described in \S\ref{sec:strawman}, Eager offloads a request on arrival unless the local engine can start it immediately, while Lazy holds such a request and offloads it only if it reaches its remote cutoff first.
Unless noted otherwise, we ran each policy three times and report the mean of the three runs.

\subsubsection{Datasets}
We evaluated \sys{} on FreeInference, an agentic-coding trace gathered from production workloads.
The trace covers 16 weeks of traffic through the FreeInference gateway: 1.19 million LLM requests in 12,002 agent sessions, from 267 accounts using 14 agent harnesses~\cite{nixon2026requests}.
For each deployment, we replayed the busiest hour of the trace, and we also added or removed sessions to test \sys{} under other loads (\S\ref{sec:ablation-load}).
Table~\ref{tab:workloads} summarizes the trace's workload for each deployment.

\begin{table}[t]
  \centering
  \caption{The coding workload as each deployment replayed it, with its prompt and output tokens. Reused prompt tokens are those that the original trace records as cached. Requests that do not fit the served model's context are excluded: 330 datacenter and 350 personal.}
  \label{tab:workloads}
  \small
  \begin{tabular*}{\columnwidth}{@{\extracolsep{\fill}}lrrrr@{}}
    \toprule
             & Requests & Sessions & Prompt (reused)       & Output \\
    \midrule
    Datacenter & 1,711  & 33       & 257.6M (98\%)         & 1.0M   \\
    Personal   & 384    & 16       & 22.1M (95\%)          & 0.2M   \\
    \bottomrule
  \end{tabular*}
\end{table}

\paragraph{Replaying traces.}
To replay each trace faithfully, we set the maximum number of output tokens for each request to be the number of recorded output tokens in the trace.
Then, we instructed the local engine to always output that number of tokens via \texttt{ignore\_eos}.
The live serverless endpoint in our main experiments did not offer this field, so we instead set the \texttt{logit\_bias} of the model's end-of-sequence (EOS) tokens to $-100$, so that the model practically never samples one.

\paragraph{Load and target load.}
We also introduce the notion of \emph{load} to quantify how much work a trace of requests imposes on the local engine.
Concretely, the load for a trace is how long it would take a given deployment to serve that trace if all requests were sent to the engine immediately, divided by the duration of the trace:
\[ \text{load} = \frac{\text{time for the engine to serve the trace's requests}}{\text{duration of the trace}}. \]

Accordingly, we define the \emph{target load} as the load that we set for an entire replay.
To raise a trace's load to its target, we randomly duplicated existing sessions in the trace (no prefix reuse across the duplicated sessions).
To lower it, we randomly removed existing sessions. The FreeInference coding trace has a load of 0.65 on the datacenter deployment but a load of 4.15 on the personal deployment, which we therefore replayed at a target load of 1.0.

\subsubsection{Testbed}
\paragraph{Local engine.}
For the datacenter deployment, we ran a live SGLang (v0.5.23) engine on a single NVIDIA H100 SXM5 94\,GB GPU as the local engine.
To keep the local engine as simple as possible, we used SGLang's default engine settings while enabling prefix-cache reporting.
The host machine's CPU was an Intel Xeon Platinum 8468.
We used \qwen with FP8 quantization as the model.

For the personal deployment, we ran a live llama.cpp~\cite{gerganov2023llamacpp} (v0.9.0) engine on a single NVIDIA DGX Spark as the local engine.
We launched llama.cpp with four slots, the default server setting, each with the model's full context of 131,072 tokens, and a batch size of 512 tokens.
We used \gptoss with MXFP4 quantization as the model.

\paragraph{Remote provider.}
For our main experiments, and for both deployments, we sent requests directly to a Parasail serverless inference endpoint.
However, a live serverless endpoint's response time is difficult to accurately control for.
To validate our results and run further experiments, such as ablations, we also used a local mock of Parasail.
This mock remote provider ran as a separate process on the same machine as the local engine.
Its function was to respond to requests with the latency given by the P95 line that we had previously profiled for Parasail (\S\ref{sec:slo}).
To mock the remote provider's prefix cache, we used a per-session prefix cache that stored the last prompt served in each session.
Each prefix was cached with a 10-minute time-to-live (TTL), and a cache hit resulted in the same cost discount as Parasail's and a full latency discount (i.e., the mock remote provider considered only uncached tokens for latency).

\paragraph{Router integration.}
In both deployments, the \sys{} server hosts the decision library in a Python process colocated with the local engine.
The server holds waiting requests outside the engine and either submits them locally or returns them to the gateway for offload.
The SGLang adapter reads engine limits at startup, observes decode progress through the output stream, subscribes to KV-cache events, and polls request counts.
We implemented the library and server with assistance from coding agents such as Claude Code.

\subsection{\sys{} Is Pareto-Optimal in Cost and SLO Violations}
\begin{figure*}[t]
  \centering
  \includegraphics{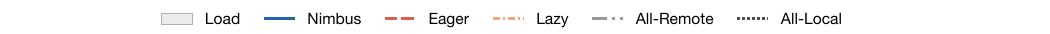}\\
  \makebox[\textwidth][c]{%
    \subcaptionbox{Datacenter deployment\label{fig:burst-timeline-datacenter}}{\includegraphics{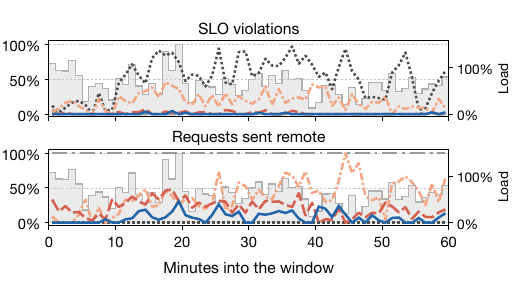}}%
    \subcaptionbox{Personal deployment\label{fig:burst-timeline-personal}}{\includegraphics{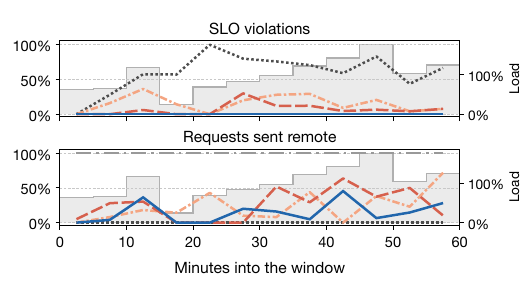}}%
  }
  \caption{The coding workload over time under each policy, minute by minute in the datacenter deployment (a) and in five-minute stretches in the personal one (b). The shaded area, on the right axis, is the load as a percentage of the local engine's maximum throughput, averaged over the same stretches: it peaks at 150\% over one minute in the datacenter deployment and at 176\% over five minutes in the personal one.}
  \label{fig:burst-timeline-coding}
\end{figure*}

\begin{figure}[t]
  \centering
  \includegraphics[width=\columnwidth]{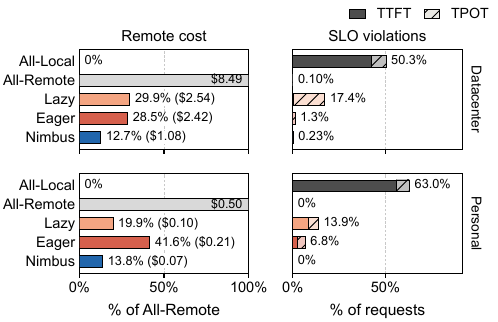}
  \caption{Remote cost and the share of requests that violated each SLO for each policy on the coding workload in the datacenter (top) and personal (bottom) deployments, each the mean of three runs. A request that violated its TTFT SLO is counted under TTFT alone, even if it violated its TPOT SLO.}
  \label{fig:results}
\end{figure}

We find that \sys{} reduced remote cost compared to both strawman policies (Figures~\ref{fig:burst-timeline-coding} and~\ref{fig:results}).
\sys{} also violated almost no SLOs, far fewer than the strawman policies.

In the datacenter deployment, \sys{} reduced remote cost by 55.3\% compared to Eager, the best strawman, while reducing SLO violations by 5.4$\times$, from 1.27\% to 0.23\% of requests.
In the personal deployment, \sys{} reduced remote cost by 30.7\% compared to Lazy, the cheaper strawman, while having no SLO violations.
Eager, the strawman with fewer SLO violations, violated SLOs for 6.8\% of requests.

\subsubsection{SLO Violations}
\begin{figure}[t]
  \centering
  \includegraphics{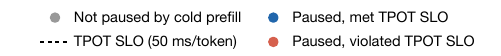}\\
  \makebox[\columnwidth][c]{%
    \subcaptionbox{Lazy\label{fig:pauses-lazy}}{\includegraphics{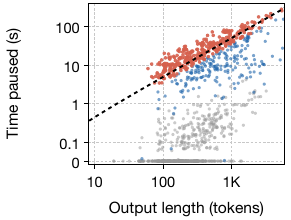}}%
    \subcaptionbox{\sys{}\label{fig:pauses-nimbus}}{\includegraphics{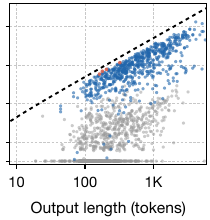}}%
  }
  \caption{The total time that each locally served request was paused by other requests' prefills, against its number of output tokens, under Lazy (a) and \sys{} (b), on the coding workload in the datacenter deployment. A cold prefill is one with at least 32,000 uncached prompt tokens. Note that requests below the TPOT SLO line can still violate their TPOT SLO when their own decode time is factored in.}
  \label{fig:pauses}
\end{figure}

All-Local violated the TTFT SLO for 42.7\% of requests and the TPOT SLO for 7.7\% of requests in the datacenter deployment, and for 55.7\% and 7.3\% of requests, respectively, in the personal deployment.
These TTFT violations come from a quickly growing backlog that the local engine cannot clear by itself, a common pain point for inference providers today.

Addressing this large, growing backlog is a central motivation of the hybrid inference problem.
The two strawman policies were designed to address it, and in the datacenter deployment they reduced TTFT SLO violations practically to 0.
All-Remote, whose every request is exposed to the tail of the remote provider's first-token latency, violated the TTFT SLO for no request.
\sys{} similarly had almost no TTFT SLO violations because, like Lazy, it offloads a request at its remote cutoff unless a certified plan can serve it locally in time.

However, many SLO violations came from long, cold prefills that stalled decoding.
Concretely, in the datacenter deployment, Lazy violated 17.0\% of requests' TPOT SLOs due to the cold prefill issue, and Eager violated 1.23\% in the same way, while \sys{} violated only 0.10\% of requests' TPOT SLOs (Figure~\ref{fig:pauses}).
We also conducted an ablation study to show that running SGLang under mixed batching does not resolve this issue (\S\ref{sec:ablation-mixed}).

To address this, \sys{} uses its calibrated timing model to predict each request's prefill time and ensures that the prefill will not violate any decoding request's TPOT SLO.
Because the TPOT SLO is a mean over all of a request's tokens, \sys{} pessimistically assumes that a request's next token could be its last, and keeps every next token within the pace that the TPOT SLO sets.

\subsubsection{Cost Reduction}
\label{sec:cost-reduction}
Along with keeping SLO violations at a minimum, \sys{} also reduced remote cost, but it beat the two strawman policies for different reasons.
We analyze the datacenter deployment here, as the personal deployment's hardware and memory model (DGX Spark with unified memory) are less common and harder to reason about.

\begin{figure}[t]
  \centering
  \includegraphics[width=\columnwidth]{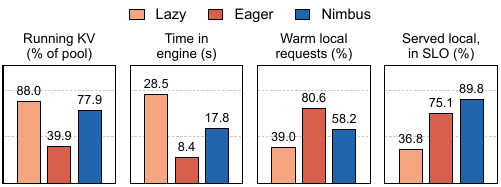}
  \caption{The local engine under each policy, over the requests that arrived in the first hour of its replay. We show the median share of the KV pool held by running requests (approximated by each request's token counts and timing), the mean time a request spent in the engine, the share of locally served requests with a warm prefill, and the share of all requests served locally within their SLOs.}
  \label{fig:engine-state}
\end{figure}

\paragraph{Blind admission results in cache thrashing.}
Lazy's blind admission of cold prefills stalls decoding requests, so running requests sit pinned in the KV pool, where they cannot be evicted.
In a burst, the result is that:
\begin{enumerate}
  \item Fewer requests fit in the KV pool, so fewer are served locally.
  \item Cached prefixes of finished requests that have future turns arriving soon face heightened eviction pressure, resulting in their subsequent turns arriving cold.
\end{enumerate}
Thus, Lazy's blind admission of cold prefills causes a \emph{cold cycle}, where large, cold prefills push out cached prefixes and so cause more cold prefills~\cite{huang2026bursts,lu2026trap}.
Concretely, under Lazy, running requests held a median of about 88\% of the KV pool, yet only 39\% of its local prefills were warm (Figure~\ref{fig:engine-state}).
Under \sys{}, running requests held a median of about 78\% of the KV pool, and 58\% of local prefills were warm.

In our experiment, we measured an average of 17,500 uncached prompt tokens being sent to the engine each second under Lazy.
With only 12\% of the KV pool available for cached prefixes on average and a total KV pool of around 1.07 million tokens, this gave a cached prefix an average lifetime of 7.3 seconds.
In contrast, with the same analysis, \sys{} gave a cached prefix an average lifetime of 18.2 seconds, a more than two-fold increase.

\paragraph{Requests with a cached prefix have the highest local serving value.}
Unlike Lazy, Eager offloads any request that the engine cannot start immediately.
As a result, although Eager kept a healthy cache, its local engine was underutilized.
Under Eager, 81\% of local prefills were warm, but running requests held a median of only 40\% of the KV pool.

Conceptually, the highest-value request to serve locally is one with a cached prefix that the engine can serve in time.
The benefits of warm prefills are two-fold: they finish much faster than cold prefills, and they add little KV pool usage on top of the existing prefix.
However, 51\% of the requests that Eager offloaded had a cached prefix and could have been served by the engine in time (Table~\ref{tab:offloads}).
In contrast, only 18\% of \sys{}'s offloaded requests met the same conditions, indicating that Eager offloaded too eagerly.

\begin{table}[t]
\small
  \centering
  \caption{The number of requests that Eager and \sys{} offloaded in one run, and the share of them that had a cached prefix in the engine and that the engine could have served in time: the request fit in the KV pool beside the running requests, and a prefill of its uncached tokens would have finished before its TTFT deadline.}
  \label{tab:offloads}
  \setlength{\tabcolsep}{6pt}
  \begin{tabular}{lrr}
    \toprule
    Policy    & Offloaded & Servable locally \\
    \midrule
    Eager & 386       & 51\%             \\
    \textbf{\sys{}} & \textbf{137} & \textbf{18\%} \\
    \bottomrule
  \end{tabular}
\end{table}

\begin{figure}[t]
  \centering
  \includegraphics[width=\columnwidth]{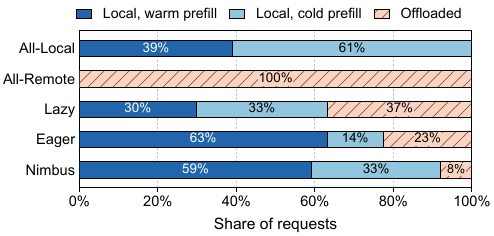}
  \caption{How each policy served the workload's requests. \sys{} serves the most requests locally. Eager has the most warm prefills only because it offloads requests that would need a cold prefill.}
  \label{fig:request-split}
\end{figure}

\paragraph{SLO-awareness gives the engine the right amount of work.}
\sys{} sat between Lazy and Eager:
\begin{enumerate}
  \item \sys{}'s median running KV pool occupancy was 10.1 percentage points lower than Lazy's and 38.0 percentage points higher than Eager's.
  \item \sys{}'s average running request spent 10.7 seconds less in the engine than under Lazy and 9.4 seconds more than under Eager.
  \item \sys{}'s share of local prefills that were warm was 19.2 percentage points higher than Lazy's and 22.4 percentage points lower than Eager's.
\end{enumerate}
However, \sys{} served approximately 1.45$\times$ as many requests locally as Lazy (492 more) and 1.19$\times$ as many as Eager (249 more; Figure~\ref{fig:request-split}), which is why it performed better than the strawman policies on both cost and SLO violations.

\subsection{\sys{} Consistently Achieves Higher Goodput}
\label{sec:ablation-load}
We define \emph{goodput}~\cite{zhong2024distserve} as the number of requests per second that the local engine serves within each request's SLOs.
It quantifies how efficiently a policy uses the local hardware.
A request that is offloaded, or that is served locally but violates an SLO, adds nothing to this metric.
We find that \sys{} consistently delivered higher goodput than every other policy.
At a target load of 1.0, \sys{}'s goodput was 4.38$\times$ that of All-Local and 1.65$\times$ that of the next-best policy for the datacenter deployment, and 2.31$\times$ and 1.43$\times$, respectively, for the personal deployment.

\begin{figure}[t]
  \centering
  \includegraphics{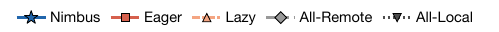}\\
  \makebox[\columnwidth][c]{%
    \subcaptionbox{Datacenter deployment\label{fig:load-sweep-datacenter}}{\includegraphics{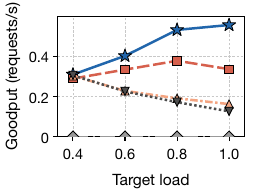}}%
    \subcaptionbox{Personal deployment\label{fig:load-sweep-personal}}{\includegraphics{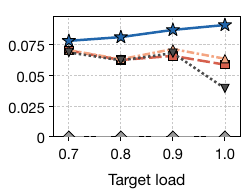}}%
  }
  \caption{The rate at which each policy served coding requests locally within their SLOs, in requests per second of the one-hour window, as the target load, a share of the local engine's maximum throughput, grows, in the datacenter (a) and personal (b) deployments. Table~\ref{tab:ablation-load} describes the runs behind each point.}
  \label{fig:load-sweep}
\end{figure}

To observe how \sys{} behaves as traffic increases, we ran the trace on a sweep of target loads from 0.4 to 1.0 for the datacenter deployment and from 0.7 to 1.0 for the personal deployment (Figure~\ref{fig:load-sweep} and Table~\ref{tab:ablation-load}).
We identify three primary trends:
\begin{enumerate}
  \item \sys{}'s goodput steadily increases, while the goodput of every other policy either plateaus or decreases (Figure~\ref{fig:load-sweep}).
  \item Remote cost and SLO violations generally increase with load for each policy.
  \item Though \sys{} always maintains its Pareto-optimal position on remote cost and SLO violations, its advantage starts tapering as load increases.
\end{enumerate}

As discussed in \S\ref{sec:cost-reduction}, \sys{} balances between overloading and underutilizing the engine to serve as many requests locally as possible.
As the load increases, \sys{} uses the spare capacity in the local engine's KV pool to serve more requests.
This optimization holds only up to a certain point, after which the local engine can serve no additional requests within their SLOs and a growing share of requests must be offloaded.
In particular, at high load, \sys{} has less opportunity to offload selectively, and all policies begin to send the same number of requests remotely.

\begin{table}[t]
  \centering
  \caption{Remote cost as a percentage of All-Remote's at each target load, with the percentage of requests that violated an SLO in parentheses, in each deployment. The datacenter's values are the mean of three runs against the mock remote provider. The personal deployment's are single runs against the mock remote provider, except at 1.0, which is the mean of three runs against the live one.}
  \label{tab:ablation-load}
  \footnotesize
  \setlength{\tabcolsep}{3pt}
  \begin{tabular}{lrrrr}
    \toprule
    Datacenter & 0.4         & 0.6          & 0.8          & 1.0          \\
    \midrule
    All-Local  & 0.0 (1.41)  & 0.0 (47.53)  & 0.0 (72.74)  & 0.0 (82.83)  \\
    All-Remote & 100 (0.00)  & 100 (0.00)   & 100 (0.00)   & 100 (0.00)   \\
    Lazy       & 0.2 (1.98)  & 24.8 (16.22) & 44.4 (20.21) & 57.6 (16.19) \\
    Eager      & 11.4 (0.12) & 28.0 (1.04)  & 41.6 (3.07)  & 54.8 (3.77)  \\
    \textbf{\sys{}} & \textbf{0.1 (0.03)} & \textbf{11.2 (0.09)} & \textbf{24.2 (0.09)} & \textbf{34.7 (0.08)} \\
    \midrule
    Personal   & 0.7         & 0.8          & 0.9          & 1.0          \\
    \midrule
    All-Local  & 0.0 (13.03) & 0.0 (29.11)  & 0.0 (31.18)  & 0.0 (63.02)  \\
    All-Remote & 100 (0.00)  & 100 (0.00)   & 100 (0.00)   & 100 (0.00)   \\
    Lazy       & 2.3 (4.93)  & 11.8 (12.03) & 13.9 (11.24) & 19.9 (13.89) \\
    Eager      & 13.1 (0.35) & 27.9 (5.06)  & 23.6 (7.87)  & 41.6 (6.77)  \\
    \textbf{\sys{}} & \textbf{1.8 (0.00)} & \textbf{3.9 (0.00)} & \textbf{8.5 (0.00)} & \textbf{13.8 (0.00)} \\
    \bottomrule
  \end{tabular}
\end{table}

\begin{figure}[t]
  \centering
  \includegraphics[width=\columnwidth]{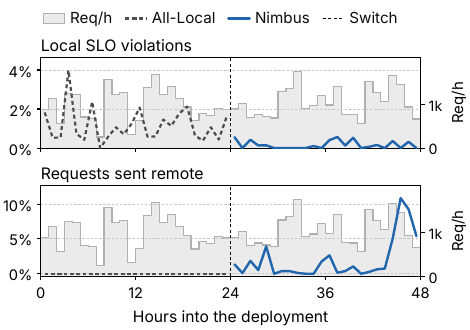}
  \caption{Local SLO violations and remote offload rate over 48 hours of live production traffic: 24 hours under All-Local, then 24 hours under \sys{}. The shaded area shows the hourly request arrival rate.}
  \label{fig:production}
\end{figure}

\subsection{Production Deployment}
\label{sec:production}
To validate \sys{} in a live production setting, we deployed it on a public LLM inference service that serves chat, API queries, and coding agents.
Following the standalone server topology in Figure~\ref{fig:arch-deployment}, the gateway forwards requests to a \sys{} server paired with a local SGLang engine serving GLM-5.3-Flash (INT4) on 2$\times$H200 GPUs.
Requests declined at arrival or at their remote cutoff return to the gateway, which streams them from Z.ai's serverless endpoint; router telemetry therefore covers only locally served requests, which it scores against the platform's 60-second TTFT and 50\,ms TPOT targets.

\subsubsection{Live Production Traffic}
Figure~\ref{fig:production} shows 48 consecutive hours of live traffic: 24 hours under the service's original All-Local routing followed by 24 hours under \sys{}.
Traffic volume matched closely across the two days, averaging roughly 1,000 requests per hour and 4.1 billion prompt tokens per day.

Under All-Local, bursts of uncached long-context prefills repeatedly stalled active decodes, causing 1.18\% of requests to violate an SLO and pushing P99 TPOT to 73.2\,ms.
\sys{} absorbed these bursts by offloading only 2.03\% of requests overall.
During calm periods (15 of the 24 hours), the offload rate stayed below 1\%; when a heavy cold-prefill burst arrived, \sys{} ramped offloading up to 10.9\% of requests and held local SLO violations in that hour to zero.
Across the 24-hour window, \sys{} reduced local SLO violations by 7.5$\times$ to 0.16\% and cut local P99 TPOT in half to 36.7\,ms.

\subsubsection{End-to-End Agentic Coding on SWE-bench}
\label{sec:swe-bench}
\begin{figure}[t]
  \centering
  \includegraphics[width=\columnwidth]{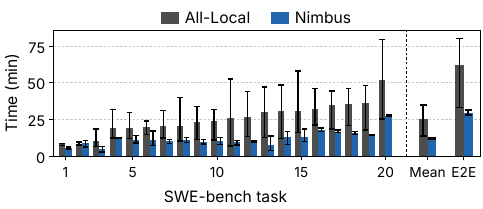}
  \caption{SWE-bench Verified replay (20 tasks at concurrency 10) alongside live production traffic, ordered by All-Local completion time, with per-task mean (Mean) and batch end-to-end (E2E) time on the right. Bars show the three-trial mean and whiskers show the min--max range.}
  \label{fig:swebench}
\end{figure}

Request-level SLO violation rates do not fully capture how long a user waits for a multi-turn coding session to finish under contention.
We therefore replayed 20 multi-turn trajectories from SWE-bench Verified~\cite{jimenez2024swebench,openai2024swebenchverified} (1,425 turns in total) at a concurrency of 10 active sessions while the server also served live public traffic.
Each worker replayed a session turn by turn, streaming the model's reply and waiting for the recorded tool execution time before sending the next turn.
We ran three alternating trials each of All-Local and \sys{}.

As shown in Figure~\ref{fig:swebench}, \sys{} cut mean per-task completion time by 2.1$\times$ (from 25.4 to 12.0 minutes) and end-to-end batch time by 2.1$\times$ (from 62.5 to 29.4 minutes).
Under All-Local, large cold background prefills contended with active coding sessions and evicted their cached prefixes, degrading P99 TPOT to 373.3\,ms.
Under \sys{}, offloading just 2.0\% of concurrent server requests, all of which were large cold background prefills, prevented KV-cache thrashing and raised the SWE-bench prefix-cache hit rate from 92.9\% to 96.5\%.
Every SWE-bench turn ran locally: each task's short cold initial prompt fit within the engine's spare capacity, and follow-up turns hit the preserved prefix cache, keeping trial P99 TPOT within 44.1\,ms.

\begin{figure*}[t]
  \centering
  \includegraphics{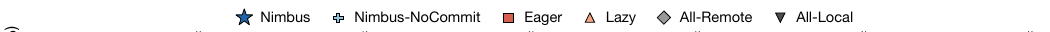}\\
  \makebox[\textwidth][c]{%
    \subcaptionbox{Baseline\label{fig:ablations-baseline}}{\includegraphics{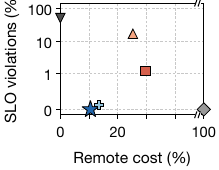}}%
    \subcaptionbox{12\,s TTFT SLO\label{fig:ablations-12s}}{\includegraphics{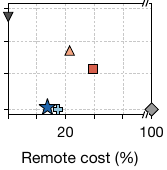}}%
    \subcaptionbox{9\,s TTFT SLO\label{fig:ablations-9s}}{\includegraphics{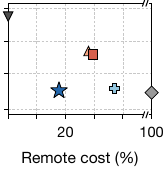}}%
    \subcaptionbox{Mixed, 8,192\label{fig:ablations-mixed-8k}}{\includegraphics{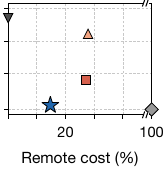}}%
    \subcaptionbox{Mixed, 4,096\label{fig:ablations-mixed-4k}}{\includegraphics{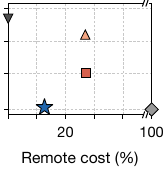}}%
    \subcaptionbox{Chat\label{fig:ablations-chat}}{\includegraphics{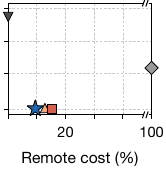}}%
  }
  \caption{Remote cost, as a percentage of All-Remote's, and SLO violations as one setting of the baseline changes. The baseline (a) is the coding workload in the datacenter deployment under the linear TTFT SLO with SGLang's default exclusive batching. We change it to a constant TTFT SLO of 12 seconds (b) and 9 seconds (c), to mixed batching with chunks of 8,192 tokens (d) and 4,096 tokens (e), and to the chat workload (f), a replay of the Bailian trace. All-Remote violates SLOs under a constant TTFT SLO because the remote provider's TTFT grows with the prompt's length, so its longest prompts miss a constant TTFT SLO. \sys{}-NoCommit is \sys{} without commitments (\S\ref{sec:ablation-commitments}); \sys{} committed 1.5\%, 4.3\%, and 17.0\% of requests under the linear, 12-second, and 9-second TTFT SLOs.}
  \label{fig:ablations}
  \label{fig:ttft-slo}
  \label{fig:results-chat}
  \label{fig:commitments}
  \label{fig:mixed-batching}
\end{figure*}

\subsection{Ablation Studies}
To understand how \sys{} behaves in other settings, we ran ablations that each change one setting of our main experiments.

\subsubsection{Constant TTFT SLOs}
\label{sec:ablation-ttft-slo}
In our main experiments, we used a TTFT SLO that is linear in the number of prompt tokens.
However, many systems and prior work use constant TTFT SLOs instead~\cite{zhong2024distserve}, even though SLO requirements should grow with the request's size~\cite{agrawal2024etalon}.

To examine how our policies behave under constant TTFT SLOs, we tested two on the coding workload: 12 seconds and 9 seconds.
For reference, the median served request was 158K tokens for coding, giving a linear TTFT SLO of 26.8 seconds.

We find that under each of these TTFT SLOs, \sys{} remained Pareto-optimal (Figure~\ref{fig:ttft-slo}).
Because both constant TTFT SLOs are tighter than the linear one on average, \sys{} offloaded more coding requests and so paid more remote cost.
However, as the TTFT SLO tightened, Lazy offloaded sooner, whereas commitment found more chances to serve requests locally past their remote cutoff, one reason why \sys{} stayed ahead of the strawman policies.

\subsubsection{Chat Workloads}
\begin{figure}[t]
  \centering
  \includegraphics{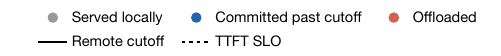}\\
  \makebox[\columnwidth][c]{%
    \subcaptionbox{Lazy\label{fig:slack-lazy}}{\includegraphics{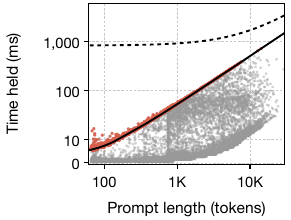}}%
    \subcaptionbox{\sys{}\label{fig:slack-nimbus}}{\includegraphics{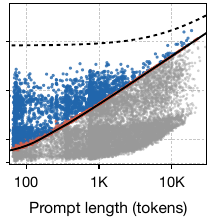}}%
  }
  \caption{How long each chat request was held before it was dispatched, against its prompt length, under Lazy (a) and \sys{} (b), in the datacenter deployment. Lazy offloads 2,835 requests at their remote cutoffs, while \sys{} commits 2,447 requests past their remote cutoffs and offloads 1,749.}
  \label{fig:slack}
\end{figure}

Although agentic coding now makes up a large share of LLM traffic~\cite{aubakirova2026stateofai}, chat remains a sizable share.
We therefore evaluated \sys{} on a 50-minute slice of the Bailian chat trace~\cite{wang2025kvcache}, a two-hour anonymized sample of chat requests to a Qwen serving cluster on Alibaba Cloud's Bailian platform.

The chat experiment's setup matched that of the datacenter deployment in our main experiments (\S\ref{sec:setup}): the same comparison policies, local engine, model, and remote provider, with the trace replayed in the same way.
For chat, whose prompts all fall below 32,768 tokens, we fitted both the median provider line and the P95 line (\S\ref{sec:slo}) over prompt lengths up to 32,768 tokens only.
The resulting TTFT SLO curve (in milliseconds) was
\[ T_{\mathrm{Chat}}(p) = 816.6 + 0.0861p, \]
giving us a TTFT SLO of 0.90 seconds at 1K prompt tokens, 1.51 at 8K, 2.19 at 16K, and 3.57 at 32K.

We find that \sys{} reduced remote cost by 26.1\% compared to Lazy, the cheaper strawman, with as few or fewer SLO violations (Figure~\ref{fig:results-chat}).

On chat, commitment gave \sys{} a substantial gain (Figure~\ref{fig:slack}).
Under the linear TTFT SLO (\S\ref{sec:slo}), \sys{} committed 15.7\% of chat requests, which accounted for all of its improvement over the strawman policies on chat.
Commitments are frequent in chat because the median chat request's TTFT SLO is about 900\,ms while the remote provider's P95 line starts at about 800\,ms, leaving Lazy a very short window before it must offload.

\subsubsection{Removing Commitments}
\label{sec:ablation-commitments}

We find that commitments have the most benefit under demanding TTFT SLOs, and thus are a mechanism for \sys{} to respond to tight TTFT SLOs.
Under the linear TTFT SLO that we defined in \S\ref{sec:slo}, \sys{} committed only 1.5\% of all coding requests.

To validate this intuition, we ran \emph{\sys{}-NoCommit}, \sys{} without commitments, under the constant TTFT SLOs of \S\ref{sec:ablation-ttft-slo}.
As the coding TTFT SLO tightens, \sys{} committed more requests, and \sys{}-NoCommit performed progressively worse relative to the strawman policies (Figure~\ref{fig:commitments}).
For instance, under a constant 9-second TTFT SLO for coding, which is 66\% tighter than the linear TTFT SLO for the median request, \sys{} committed 17\% of all requests.
Under this TTFT SLO, \sys{}-NoCommit was 32\% more expensive than the cheaper strawman policy, while \sys{} was 37\% less expensive.

\subsubsection{Mixed Batching}
\label{sec:ablation-mixed}
Our main experiments show that cold prefills threaten SLOs because they pause decoding requests and so risk TPOT SLO violations.
The mainstream remedy for long decode stalls is mixed batching, which combines prefill and decode in a single step~\cite{agrawal2024sarathi} and is enabled by default in vLLM V1.

To examine how our policies interact with mixed batching, we tested with chunk sizes of 8,192 (the default) and 4,096.
We find that even with mixed batching enabled in SGLang, the policies performed about the same in both remote cost and SLO violations (Figure~\ref{fig:mixed-batching}).
Even with mixed batching, each engine step still took much longer than the 50\,ms TPOT SLO.
For instance, with the default mixed batch chunk size of 8,192, one engine step took 369\,ms, or 7.4$\times$ the TPOT SLO.

\section{Related Work}
\label{sec:related}

\paragraph{Paid overflow for LLM inference.}
A remote provider can absorb a burst without adding GPUs to the local deployment.
Azure OpenAI redirects requests rejected for overload to a pay-as-you-go deployment of the same model~\cite{azure2025spillover}.
Such spillover offloads at once, but an overloaded engine may still free up in time to serve a waiting request.
For a streaming LLM, deciding how long to wait means leaving enough time for the provider to return the first token.
\sys{} profiles that latency to set a remote cutoff, then decides at the cutoff whether the request can still meet its SLOs locally (\S\ref{sec:cc}).

\paragraph{SLO-aware LLM scheduling.}
A long prefill can finish before its own deadline and still interrupt decodes already in progress.
Chunked prefill~\cite{agrawal2024sarathi} and prefill--decode disaggregation~\cite{zhong2024distserve} can reduce this interference.
Mooncake~\cite{qin2025mooncake} predicts first-token and decoding latency to reject requests early under overload.
SLOs-Serve~\cite{chen2025slosserve} plans batches around both latency targets and can send requests that do not fit to another replica or a best-effort tier.
These schedulers decide how much work their deployment can take on.
\sys{} makes a related decision in the gateway or the local engine: it checks whether the local engine can meet a new request's SLOs without breaking those of requests already committed or decoding.
If it cannot certify that plan at the cutoff, it sends the request to the remote provider.

\paragraph{Prefix reuse in multi-turn LLM serving.}
When a burst evicts cached prefixes, later turns that need them have to recompute them.
Slower turns keep more sessions active, putting more pressure on the same cache even after arrivals return to normal~\cite{lu2026trap,huang2026bursts}.
Preble~\cite{srivatsa2025preble} considers eviction cost when it balances load and prefix reuse across replicas.
Basin~\cite{lu2026trap} limits session admissions, while the gateway controller in \emph{Bursts That Outlast Themselves}~\cite{huang2026bursts} pauses sessions between turns.
These approaches place or defer work within a serving deployment.
\sys{} can send a cold request to the provider when it cannot fit the request into its local plan, leaving more room for prefixes that later turns will need.

\section{Conclusion}
In this paper, we introduced the hybrid inference problem: when and what to offload to minimize cost while not violating latency SLOs.
\sys{} addresses this problem, and our evaluation across three models, three kinds of GPUs, and coding and chat workloads shows that it is a cost-effective, SLO-compliant router.
As open-weight models and local hardware keep improving, more operators will serve their own traffic and face this problem.
We hope this work invites further exploration of how inference serving can be democratized by supplementing limited local hardware with remote providers.

\bibliographystyle{plain}
\bibliography{refs}

\end{document}